\documentclass[11pt]{article}
\usepackage{graphicx} 
\usepackage{natbib}
\usepackage{amssymb,amsfonts,amsmath,amsthm}
\usepackage{bbm,bm}
\usepackage{dsfont}
\usepackage{booktabs}
\usepackage[top=1in, bottom=1.25in, left=1.25in, right=1.25in]{geometry}

\usepackage{color}

\usepackage{setspace}

\title{On the use of LASSO for predictive regressions for excess returns\thanks{The authors gratefully acknowledge financial support from the German Research
Foundation (DFG) within TRR 391: Spatio-temporal Statistics for the Transition of Energy and
Transport (520388526).}}
\author{Svenja Jedhoff\thanks{TU Dortmund  University, Department of Statistics, Vogelpothsweg 87, 44221 Dortmund, Germany}\ \and 
Paul-Christian Bürkner$^\dagger$ \and 
Matei Demetrescu$^\dagger$\ \and 
Andreas Groll$^\dagger$\ \and
Christoph Hanck\thanks{Department of Economics, University Duisburg-Essen, Universitätstrasse 12, 45117, Essen, Germany} \ \thanks{Corresponding author. Email: christoph.hanck@vwl.uni-due.de}}
\date{}

\begin{document}

\maketitle

\begin{abstract}
    The Least Absolute Shrinkage and Selection Operator (LASSO) is a popular tool for high-dimensional regression problems that preserves interpretability of the fitted models. Financial predictors for stock returns exhibit, however, specific empirical features such as high and unknown degrees of persistence and cross-sectional dependence. Through spurious correlation effects, these features can cause inferential problems that may affect the LASSO's predictive and parameter recovery performance. We therefore study the behavior of various LASSO variants in the presence of many possibly persistent regressors, while capturing further relevant empirical features such as weak regression signal and model sparsity. In simulations as well as an empirical illustration to the \citet{goyal/etal2024comprehensive} equity premium dataset, we find that the LASSO-based approaches are surprisingly robust to the above-mentioned features when compared to benchmarks such as OLS and Random Forests. We also find, however, that more flexible approaches that go beyond a pure $L_1$ penalty, such as the Elastic Net or Bayesian horseshoe priors, can yield substantial gains in both predictive performance and parameter recovery.
    
    \medskip
    
    \medskip
    
\end{abstract}

\bigskip

\newpage

\onehalfspacing

\section{Introduction}

Predictive regressions for stock returns are a central tool in both academic finance research and practical financial management. They allow one to quantify the predictive information of observable variables about future returns and thus represent the link between theoretical models of risk premia  and empirical evidence (\citealp{CampbellShiller1988}; \citealp{FamaFrench1989}). On the more practical side, investment strategies typically depend on estimates of expected future returns which predictive regressions may be able to deliver timely.

Formally, the predictive regression model we consider can be written as
\begin{equation}\label{eq:predictive-regression}
y_{t} = \alpha + \bm{\beta} ^\top \mathbf{x}_{t-1} + 
\varepsilon_{t},
\end{equation}
where $y_{t}$ denotes the excess return on an asset or  portfolio between periods $t-1$ and $t$, $\mathbf {x}_{t-1}$ is a vector of $K$ predictor variables known at time $t$, and $\varepsilon_{t}$ is an error term capturing unpredictable shocks. The coefficient vector $\bm\beta$ measures the degree of return predictability: if at least one of its components is non-zero, the corresponding predictors contain information about the expected return.

To operationalize the regression model \eqref{eq:predictive-regression}, a number of specific predictors have been proposed in the financial literature. Among others, researchers have used the dividend–price ratio \citep{02aef6e4-2b18-354f-997a-803c1ff74eb1}, the earnings–price ratio and book-to-market ratio \citep{Lewellen2004}, interest-rate related variables such as the term spread 
or the default spread 
\citep{FamaFrench1989}, as well as macroeconomic factors such as consumption or wealth  \citep{LettauLudvigson2001}. These studies, like many others building on them,  work in  a fairly low-dimensional setup. 

However, as ever more candidate predictors come available in today's data-rich financial environments, it becomes essential to distinguish between actual and  spurious predictors and, at the same time, to produce good forecasts from a large set of candidates. In recent years, financial researchers have therefore started to  adopt high-dimensional and regularization techniques, among which the Least Absolute Shrinkage and Selection Operator (LASSO; \citealp{tibshirani1996}) plays a prominent role. 
In general, regularization approaches can address multicollinearity among predictors and the overfitting that arises when many potential predictors are considered simultaneously. Furthermore, by setting some coefficients exactly to zero, the LASSO performs variable selection automatically and retains only a subset of predictors, which yields sparse and interpretable predictive regressions.  
Along these lines, \citet{rapach2013international} appear to be among the first to use the LASSO for stock return forecasting. More recently, \cite {FengGiglioXiu2020} used LASSO-based techniques to extract relevant factors for expected returns from large sets of characteristics,  \citet{GuKellyXiu2020} applied machine learning methods (LASSO, Elastic Net, or Random Forests) to cross-sectional stock returns using several firm characteristics as predictors, while \citet{li2025forecasting} deployed the LASSO for stock return prediction in a mixed-frequency data environment.

Predictive regressions are known to face several econometric difficulties that arise from the statistical properties of the predictors and the nature of financial return data. For instance, inference requires careful treatment of biases induced by persistent, near-unit root regressors \citep{Stambaugh1999}; see \citet{campbell2008viewpoint} and \citet{phillips2015pitfalls} for a more comprehensive discussion. These challenges affect both estimation and inference based on OLS, which has led to methodological developments such as bias-corrected estimators \citep{amihud2004predictive,amihud2010predictive} or persistence-robust inference based on the IVX approach \citep{campbell2006efficient,kostakis/etal2010pqr,breitung/demetrescu2011rag}.
Indeed, empirical findings generally indicate that many of the predictors routinely employed in applied work are highly persistent: the sum of their fitted autoregressive coefficients is often close to one, so that they behave like stochastically trending series; see, e.g.,\ \citet{campbell2006efficient,GoyalWelch2008,goyal/etal2024comprehensive}. Since the LASSO is a regularized OLS estimation procedure, one may expect that it will be affected by regressor persistence as well. In fact, \citet{lee/etal2022onlasso} point out some theoretical limitations of the LASSO under persistent predictors exhibiting common trends and propose a Twin Adapted LASSO to deal with such situations.

What is more, predictor variables often share common economic sources (e.g., valuation ratios correlate strongly with interest rate spreads), which leads to multicollinearity when they are included jointly. This complicates the interpretation of individual coefficients, as the contribution of each predictor is hard to separate from that of the others. For persistent regressors, the phenomenon of spurious correlation \citep{GrangerNewbold1974} complicates matters further: stochastic trends in persistent predictors induce an apparent correlation between them, even if they are unrelated. This is relevant for the present work because correlated regressors are a well-known issue for the LASSO when it comes to identifying influential predictors, even if the LASSO may still forecast well. \citet{bratsberg/etal2025Lasso} provide a recent contribution to this issue, but consider a correlation that is not spurious.
One might thus be concerned that shrinkage techniques such as the LASSO, or one of its many offsprings, perform poorly in terms of both parameter recovery and predictive performance. 


We therefore systematically examine how several popular LASSO-type estimators can handle these challenges, namely high-dimensional stationary and near-integrated predictors. We consider two goals: structure discovery, i.e. identifying the truly relevant predictors, and pure forecasting, under various coefficient structures as well as weak regression signals. Although we aim to separate structure discovery and forecasting performance, we acknowledge that in practice there may be some overlap between these two goals of LASSO. To assess the effectiveness of these approaches, we compare them relative to several classical as well as recent alternatives, including OLS as a benchmark as well as more modern methods such as Bayesian regularization techniques and Random Forests.

The data generating process (DGP) used to address these questions is designed to replicate several features relevant in typical predictive regressions, among them the properties of persistence and dependence discussed above. In addition, we allow for a mixture of stationary and nonstationary factors as well as idiosyncratic variation driving the predictors, and consider representative sample sizes, predictor dimensions, and combinations of relevant and irrelevant predictors. 

Our results suggest some interesting properties of the LASSO and related techniques. More concretely, we find that, even under persistence and strong dependence among predictors, classical LASSO techniques do outperform widely-used benchmarks such as OLS or Random Forests across a wide variety of practically relevant sample sizes and other parameter settings in our DGP. We posit that LASSO-implied shrinkage counterbalances the Stambaugh bias to a substantial extent, thus stabilizing forecasting performance of the LASSO and related methods.

That said, we find that alternatives from the regularization literature such as Elastic Nets or horseshoe prior-based Bayesian models in turn outperform plain LASSO approaches, plausibly in view of their better capability of handling (spuriously) correlated predictors. 

Our real-world case study to the equity premium dataset of \citet{goyal/etal2024comprehensive} provides additional results illustrating the main findings of the simulation study. In such a scenario with arguably small predictability, the considered shrinkage approaches plausibly perform similarly to historical mean benchmarks.

The remainder of this paper is organized as follows. In Section~\ref{sec:methods}, the underlying statistical methodology is introduced. Next, an extensive simulation study is performed in Section~\ref{sec:sim} and some evaluation metrics are established. Moreover, a case study is presented in Section~\ref{sec:casestudy}. Finally, the manuscript concludes in Section~\ref{sec:discuss}, where major results are discussed and a short outlook is given.

\section{Methods}
\label{sec:methods}

This section provides an overview of the classic frequentist and Bayesian regularization methods considered in this paper. We  start with the most common frequentist penalization approaches: the standard LASSO, its extension to the relaxed LASSO, a post-LASSO extension based on the popular IVX approach  \citep{kostakis/etal2010pqr} for predictive regressions, and the Elastic Net (see Sections~\ref{sec:lasso:regul}-\ref{sec:elastic:regul}). We then briefly introduce the regularized horseshoe prior as a Bayesian alternative (see Section~\ref{sec:Bayes:regul}), as well as the Random Forest as a machine learning benchmark.

\subsection{LASSO}\label{sec:lasso:regul}

One of the most standard methods of regularization is the {\em Least Absolute Shrinkage and Selection Operator} (LASSO), introduced by \citet{tibshirani1996}. The idea of the LASSO is to add an L$_1$ penalty on the regression coefficients $\beta_j$ to the log-likelihood of the model, i.e.
\begin{equation}\label{eq:lasso:pen}
    \ell_{p}(\pmb{\theta}) = \ell(\pmb{\theta}) - \lambda \sum\limits_{j=1}^K |\beta_j|\,,
\end{equation}
where $\ell(\pmb{\theta})$ is the log-likelihood of the model, $\pmb{\theta}$ is a vector collecting all unknown model parameters and $\lambda\in [0, \infty)$ is a penalty parameter that controls the strength of the penalization and thus the amount of shrinkage of the coefficients. It needs to be tuned, typically by cross-validation. As $\lambda$ increases from $0$, the regression coefficients are shrunk and some of them are set to exactly zero, so that the number of predictors retained in the model decreases from $K$ down to $0$. This property makes LASSO particularly useful in high-dimensional settings, especially when there are more covariates than observations ($K > T$).
The LASSO estimate is given by the vector $\hat{\pmb{\beta}}^{\text{lasso}}$ that maximizes the penalized log-likelihood in \eqref{eq:lasso:pen}. An efficient implementation of the LASSO is available in the \texttt{glmnet} R package \citep{friedman2010regularization}. More details on this technique can be found e.g.\ in \citet{hastie2015statistical} or \citet{hastie2009elements}.

\subsection{Post-LASSO}\label{sec:post:regul}

A more recent extension of the LASSO is the {\em relaxed LASSO} \citep{Meinshausen2007}, which modifies the original procedure in two stages.
In the first stage, variable selection is performed with the standard LASSO estimator, which maximizes the penalized log-likelihood~\eqref{eq:lasso:pen}.
This yields an active set of selected variables
\begin{equation}
    \mathcal{M}_\lambda = \{ j : \hat{\beta}^{\text{lasso}}_j(\lambda) \neq 0 \}.
\end{equation}

In the second stage, the coefficients are re-estimated on this active set with reduced shrinkage. Specifically, the relaxed LASSO estimator is defined as
\begin{equation}
\hat{\pmb\beta}^{\text{relaxed}}(\lambda,\phi)
=
\phi\, \hat{\pmb\beta}^{\text{lasso}}(\lambda)
+
(1-\phi)\,\hat{\pmb\beta}^{\text{ML}}_{\mathcal{M}_\lambda},
\quad \phi \in [0,1],
\end{equation}
where $\hat{\pmb\beta}^{\text{ML}}_{\mathcal{M}_\lambda}$ denotes the unregularized maximum likelihood (ML) estimator restricted to the active set~$\mathcal{M}_\lambda$. As before, $\lambda$ controls the strength of the penalty and thus how many covariates are retained in the model. The second hyperparameter $\phi$ controls the amount of shrinkage of the retained coefficients: it interpolates between the original LASSO solution ($\phi=1$) and the unpenalized ML refit on the selected variables ($\phi=0$).
This latter case is also known as the {\em post-LASSO}. 
For simplicity and to avoid time-consuming multidimensional tuning, we restrict ourselves in this work to those two extreme cases, $\phi=1$ (regular LASSO, see Section~\ref{sec:lasso:regul} above) and $\phi=0$ (post-LASSO). \footnote{In \texttt{glmnet}, this can be easily done by setting argument \texttt{relax=TRUE}. For more details, we strongly recommend the \texttt{relax.pdf} vignette that comes along with the package.} 

\subsection{Post-LASSO IVX}\label{sec:post:ivx}

The Post-LASSO IVX combines LASSO-based variable selection with a post-selection instrumental variables estimation that uses so-called IVX 
instruments. As for the post-LASSO above, one first selects a sparse set of relevant predictors with the LASSO. In a second step, the coefficients of the selected predictors are re-estimated without penalization, using IVX instrumentation.
The IVX approach allows for standard inference and reduces bias, even in the presence of highly persistent and potentially endogenous predictors. 
The IVX methodology goes back to \citet{phillips2009econometric} and was adopted for predictive regressions by \citet{kostakis/etal2010pqr}; see also \citet{breitung/demetrescu2011rag}. While IVX predictive regression aims at robust estimation and inference under persistence and endogeneity, it is not designed for high-dimensional settings. \citet{GaoLeeMeiShi2026} recently proposed an IVX-based desparsified LASSO and derived favorable limiting properties. Their approach is, however, computationally more involved than our Post-Lasso application of the IVX method. Since our aim is not to conduct parameter tests, we stick here to the two-step structure of the post-LASSO approach.

IVX  \citep{phillips2009econometric} constructs, for each predictor $x_{j,t}$, an instrument $z_{j,t}$ by filtering its first differences $\Delta x_{j,t} = x_{j,t} - x_{j, t-1}$:
\begin{equation}
  z_{j,t} = \varrho\, z_{j,t-1} + \Delta x_{j,t}, \qquad z_{j,0} = 0, \qquad \varrho = 1 - \frac{a}{T^{\eta}},
  \label{eq:ivx}
\end{equation}
or equivalently $z_{j,t} = \sum_{s=1}^{t} \varrho^{\,t-s} \Delta x_{j,s}$. Here, $T$ is the number of observations in the estimation sample, and $a>0$ and $\eta\in(0,1)$ are tuning constants chosen by the user. 
Stacking the instruments in $\boldsymbol{z}_t = (z_{1,t},\dots,z_{p,t})'$, this ensures that $\boldsymbol{z}_t$ is less persistent than $\boldsymbol{x}_t$ when $\boldsymbol{x}_t$ is near-integrated, while $\boldsymbol{z}_t \approx \boldsymbol{x}_t - \mathbb{E}[\boldsymbol{x}_t]$ when $\boldsymbol{x}_t$ is weakly persistent.
Since $\boldsymbol{z}_t$ remains correlated with $\boldsymbol{x}_t$ but is less persistent, instrumenting the selected predictors by their IVX counterparts restores standard inference.
Subsequently, estimation and inference are performed with standard instrumental variable procedures using the generated instruments. In R, we have implemented the method based on the \texttt{glmnet} package for the LASSO-step, followed by IVX estimation.

\subsection{Elastic net}\label{sec:elastic:regul}

Another extension of the classic LASSO is the {\em Elastic Net} \citep{zou2005}, which estimates the regression 
coefficients by solving the following penalized maximum likelihood problem
\begin{equation}
\ell_{el}(\pmb\theta) = \ell(\pmb\theta)
-
\lambda
\left(
\alpha\, \|\pmb\beta\|_1
+
(1-\alpha)\,\|\pmb\beta\|_2^2
\right)\,,
\end{equation}
where $\lambda \ge 0$ controls the overall strength of penalization, and $\alpha \in [0,1]$ is another hyperparameter that determines the mixture of the L$_1$- and L$_2$-penalties and thus between classic LASSO ($\alpha = 1$) and ridge regression ($\alpha = 0$) \citep{HoeKen:70}. 

Like the LASSO, the Elastic Net performs variable selection and coefficient shrinkage simultaneously. The L$_1$-component $\|\pmb\beta\|_1$ induces sparsity by setting some coefficients exactly to zero, while the L$_2$-component $\|\pmb\beta\|_2^2$ stabilizes the solution and encourages grouped selection of correlated predictors.

The Elastic Net is motivated by limitations of both LASSO and ridge regression. In the presence of highly correlated predictors, LASSO tends to select only one variable from a correlated group and ignore the others, which can lead to instability in model selection. Moreover, when $K \gg T$, the LASSO can select at most $T$ variables and may suffer from excessive shrinkage bias. Ridge regression, in contrast, handles multicollinearity 
well and provides stable estimates, but it does not perform variable selection since it does not set coefficients exactly to zero. By combining both penalties, the Elastic Net achieves sparsity as well as improved stability in the presence of correlated predictors.

\subsection{Bayesian model: Regularized horseshoe prior}\label{sec:Bayes:regul}

An alternative to the frequentist models presented above are Bayesian regression models with shrinkage priors, 
which offer built-in uncertainty quantification through posterior distributions over the model parameters. We consider 
one such prior: the regularized horseshoe \citep{piironen_sparsity_2017}.

The regularized horseshoe extends the original horseshoe prior \citep{carvalho_handling_2009, carvalho_horseshoe_2010}. The 
standard horseshoe prior uses a global shrinkage parameter $\tau$ and local scales $\omega_j$ for each coefficient~$\beta_j$:
\begin{align}
    \beta_j \mid \omega_j, \tau &\sim \mathcal{N}(0, \tau^2 \omega_j^2), \\
    \omega_j &\sim \mathcal{C}^+(0,1), \quad j=1, \dots, K,
\end{align}
where $\mathcal{C}^+$ denotes the half-Cauchy distribution.
The global parameter $\tau$ shrinks all coefficients toward zero, while the heavy-tailed local scales $\omega_j$ allow individual coefficients to escape this shrinkage. The prior therefore places substantial mass both near zero and on large values, which favors solutions in which most coefficients are shrunk strongly while a few remain essentially unshrunk. Although this is often desirable, it can be problematic when parameters are only weakly identified, because large coefficients are then not regularized at all \citep{piironen_sparsity_2017}.

The regularized horseshoe addresses this by ensuring that all coefficients receive at least a moderate degree of shrinkage. 
This is achieved by replacing $\omega_j^2$ with a regularized version:
\begin{align}
    \beta_j \mid \omega_j, \tau, c &\sim \mathcal{N}(0, \tau^2 \tilde{\omega}_j^2), \quad \tilde{\omega}_j^2 = \frac{c^2 \omega_j^2}{c^2 + \tau^2 \omega_j^2}, \\
    \omega_j &\sim \mathcal{C}^+(0,1), \quad j=1, \dots, K.
\end{align}
When a coefficient is close to zero, $\tau^2 \omega_j^2 \ll c^2$, so $\tilde{\omega}_j^2 \approx \omega_j^2$ and the 
prior reduces to the standard horseshoe. When a coefficient is large, $\tilde{\omega}_j^2 \to c^2/\tau^2$ and the prior 
approaches $\mathcal{N}(0, c^2)$. The regularized horseshoe therefore shrinks small signals as the standard horseshoe does, 
while also regularizing large coefficients through a Gaussian slab with variance $c^2$ \citep{mitchell_bayesian_1988, george_variable_1993}.

In all experiments, we use the \texttt{brms} package \citep{burkner_brms_2017} in R, which interfaces with the probabilistic 
programming language \texttt{Stan} \citep{stan_development_team_stan_2024} to fit the Bayesian models.

\subsection{Random Forest}

Finally, we compare the different regularization methods from above with a flexible machine learning method, the Random Forest (RF) \citep{Breiman:2001}. RFs are ensembles of decision trees that are widely used for both classification and regression. In contrast to linear models considered so far, they capture non-linear effects and complex interactions between the predictors without having to specify them in advance. The core idea is to grow a large number of individual decision trees (often several thousand, e.g., $B=5000$) on different bootstrap samples of the training data, each on a different random sample of the training data. When a split is considered, only a random subset of the predictors is inspected, and the best split among this subset is chosen. This dual source of randomness (bootstrap sampling + randomized feature selection) yields trees that are only weakly correlated, which markedly reduces the variance of the aggregated model without substantially increasing its bias.

In a regression setting, each new observation $i$ is passed down to all $B$ trees, producing a tree-specific prediction $\hat{y}_i^{(b)}$ for tree $b$. The final prediction is obtained by averaging over all trees, i.e.,
\begin{align}
    \hat{y}_i = \frac{1}{B} \sum_{b=1}^{B} \hat{y}_i^{(b)}.
\end{align}
We use the \texttt{cforest} function from the \texttt{party} package \citep{Hotetal:2006}, which is based on conditional inference trees (\texttt{ctrees}) and offers an unbiased variable-selection procedure even when predictors have different scales (e.g., metric vs.\ categorical). 
In contrast, the classical algorithm of \citet{Breiman:2001}, as implemented, e.g., in the \texttt{ranger} package \citep{ranger}, tends to favor predictors with many possible split points.
Since averaging over many diverse trees reduces overfitting, RFs typically yield stable predictions. Note, however, that RF predictions are averages of observed training responses and therefore cannot extrapolate beyond the range of the training data.

\section{Simulation Study}
\label{sec:sim}

In this section, we present the results of an extensive simulation study that compares the methods introduced above in the presence of persistent regressors. Section~\ref{sec:dgp} describes the data-generating process, and Section~\ref{sec:metrics} introduces the evaluation metrics for predictive performance and parameter recovery. The results are then presented for predictive performance in Section~\ref{subsec:pred} and for parameter recovery in Section~\ref{subsec:recov}.

\subsection{Data-Generating Process}
\label{sec:dgp}

We first describe the data-generating process (DGP) used to evaluate high-dimensional regression procedures for the predictive regression in Equation~\eqref{eq:predictive-regression}. The DGP includes both stationary and non-stationary regressors. Their persistence, which varies in strength, may stem from common factors or be idiosyncratic. Moreover, the regressors' innovations may be contemporaneously correlated with the regression disturbance.

We consider a sample of length $T$ with $K$ regressors $\mathbf{x}_{t-1}$. Two sets of latent common factors can be active: $r_0$ stationary factors $\mathbf{f}_{0t}$ and $r_1$ local-to-unity factors $\mathbf{f}_{1t}$. The regressors $\mathbf{x}_{t-1}$ are partitioned into three blocks, which we refer to as regressor types: a block that loads on the stationary factors, a block that loads on the local-to-unity factors, and a residual block that is purely idiosyncratic. Let $K_{\text{stat}}$, $K_{\text{non}}$, and $K_{\text{id}} = K - K_{\text{stat}} - K_{\text{non}}$ denote the sizes of these blocks, and let $\bm\Lambda_0 \in \mathbb{R}^{K\times r_0}$ and $\bm\Lambda_1 \in \mathbb{R}^{K\times r_1}$ be the corresponding loading matrices. The block sizes depend on how many of the three types are active. If all three types are present, the regressors are split equally, $K_{\text{stat}} = K_{\text{non}} = K_{\text{id}} = K/3$. If two types are present, the $K$ regressors are divided evenly between them, and if only one type is present, all $K$ regressors belong to it.\footnote{Scenarios in which no type is active are excluded.}

Conditional on the chosen partition, the loadings are random but fixed across $t$, i.e., they are drawn once per dataset. The regressors are ordered such that the stationary-loaded block comes first, the idiosyncratic block second, and the local-to-unity-loaded block last. The first $K_{\text{stat}}$ rows of $\bm\Lambda_0$ contain independent draws from a uniform distribution $\mathcal{U}[0.4,0.8]$, and the remaining rows are set to zero. Likewise, the last $K_{\text{non}}$ rows of $\bm\Lambda_1$ contain independent draws from $\mathcal{U}[-0.2,0.2]$, and the remaining rows are set to zero.

The innovations that drive the system at time $t$ are jointly normal and collected in
\begin{equation}
    \bm\psi_t = \begin{pmatrix} \bm\varepsilon_t \\ \bm\eta_{0t} \\ \bm\eta_{1t} \\ u_t \end{pmatrix}
\in \mathbb{R}^{K+r_0+r_1+1},
\qquad
\bm\xi_t = \begin{pmatrix} \bm\varepsilon_t \\ \bm\eta_{0t} \\ \bm\eta_{1t} \end{pmatrix}
\in \mathbb{R}^{K+r_0+r_1},
\end{equation}
where $\bm\varepsilon_t$ comprises the $K$ idiosyncratic shocks, $\bm\eta_{0t}$ and $\bm\eta_{1t}$ are the factor innovations, and $u_t$ is the regression disturbance. The covariance of $\bm\xi_t$ and its contemporaneous correlation with $u_t$ are set as follows. Let
\begin{equation}
\mathbf{H} = \mathbf{I}_{K+r_0+r_1} + \mathbf{a}\,\mathbf{a}^\top,
\end{equation}
where $\mathbf{a}\in\mathbb{R}^{K+r_0+r_1}$ has independent components drawn from $\mathcal{U}[2,5]$ in the setting with \emph{correlated loadings}, and $\mathbf{a}=\mathbf{0}$ in the setting with \emph{uncorrelated loadings}, which yields $\mathbf{H}=\mathbf{I}$. Since $\mathbf{H}$ then has a one-factor structure, $\mathbf{a}$ contains the loadings of a common factor that drives the innovations $\bm\xi_t$. These loadings are distinct from the factor loadings $\bm\Lambda_0$ and $\bm\Lambda_1$ of the regressors.
Contemporaneous correlation between $\bm\xi_t$ and $u_t$ is introduced through a vector $\mathbf{c}\in\mathbb{R}^{K+r_0+r_1}$ with independent entries drawn from $\mathcal{U}[-15,-10]$. The variance of $u_t$ is set to
\begin{equation}
v_u = \mathbf{c}^\top \mathbf{H}^{-1} \mathbf{c} + 0.2,
\end{equation}
which ensures that the Schur complement yields $\operatorname{Var}(u_t \mid \bm\xi_t)=0.2$ and that the joint covariance matrix is positive definite. With these ingredients, the innovations are i.i.d.\ across $t$ and satisfy
\begin{equation}
\bm\psi_t \sim \mathcal{N}\!\left(\mathbf{0},\;
\begin{pmatrix}
\mathbf{H} & \mathbf{c} \\
\mathbf{c}^\top & v_u
\end{pmatrix}\right).
\end{equation}

The latent factors evolve as stable or non-stationary autoregressions driven by their respective innovations. The $r_0$ stationary factors follow
\begin{equation}
\mathbf{f}_{0t} = \bm\Gamma_0\, \mathbf{f}_{0,t-1} + \bm\eta_{0t},
\end{equation}
where $\bm\Gamma_0$ is diagonal with diagonal entries drawn independently from $\mathcal{U}[0.2,0.8]$. The $r_1$ local-to-unity factors follow
\begin{equation}
\mathbf{f}_{1t} = \bm\Gamma_1\, \mathbf{f}_{1,t-1} + \bm\eta_{1t},
\qquad
\bm\Gamma_1 = \mathbf{I}_{r_1} - \frac{1}{T}\,\mathbf{C},
\qquad
\mathbf{C} = 0.05\cdot\mathbf{I}_{r_1},
\end{equation}
so that each component has autoregressive coefficient $1-0.05/T$. The initial states are set to zero; under Gaussian innovations, this choice has no asymptotic bearing on the stationary regime and is inconsequential for the non-stationary regime over the horizons we consider.

Each observed regressor additionally contains an idiosyncratic AR(1) component. For $j=1,\dots,K$ we define
\begin{equation}
e_{j,t} = \gamma_j\, e_{j,t-1} + \varepsilon_{j,t},
\qquad
\gamma_j \sim \mathcal{U}[-0.3,0.3],
\end{equation}
with $e_{j,0}=0$. Writing $\mathbf{e}_t=(e_{1,t},\dots,e_{K,t})^\top$, the $K\times 1$ regressor vector follows the factor structure
\begin{equation}
\mathbf{x}_t = \bm\Lambda_0\,\mathbf{f}_{0t} + \bm\Lambda_1\,\mathbf{f}_{1t} + \mathbf{e}_t.
\end{equation}
By construction, only the first $K_{\text{stat}}$ rows of $\bm\Lambda_0$ and the last $K_{\text{non}}$ rows of $\bm\Lambda_1$ are non-zero, so the middle block of $K_{\text{id}}$ regressors is driven purely by $\mathbf{e}_t$.

The outcome is generated from the lagged regressors, which keeps the regressors predetermined with respect to the disturbance. Specifically, for $t=2,\dots,T$ we generate
\begin{equation}
y_{t} = \mathbf{x}_{t-1}^\top \bm\beta + u_{t}.
\end{equation}
Because the innovations are i.i.d.\ across $t$, $\mathbf{x}_{t-1}$ depends only on $\bm\psi_1,\dots,\bm\psi_{t-1}$, whereas $u_t$ is a component of $\bm\psi_t$, so that $\mathbf{x}_{t-1}$ and $u_t$ are independent. This timing, common in IVX-style designs, permits contemporaneous correlation between the \emph{current} regressor innovations and the disturbance without violating this independence.

The regression coefficients are sparse, and their magnitudes scale with $T$ in a way that differentiates the stationary and idiosyncratic blocks from the local-to-unity block. Let $\mathcal{J}_{\text{id}}$, $\mathcal{J}_{\text{stat}}$, and $\mathcal{J}_{\text{non}}$ denote the index sets of the idiosyncratic, stationary-loaded, and local-to-unity-loaded regressors, respectively, with cardinalities $K_{\text{id}}$, $K_{\text{stat}}$, and $K_{\text{non}}$. Within each block $b\in\{\text{id},\text{stat},\text{non}\}$, the number of non-zero coefficients is
\begin{equation}
\#\{j\in \mathcal{J}_b:\beta_j\neq 0\} = \mathrm{round}\!\left(\frac{K_b}{2}\cdot \frac{1}{\sqrt{K/12}}\right),
\end{equation}
so that the total number of signals grows on the order of $\sqrt{K}$. The non-zero magnitudes are drawn independently according to
\begin{equation}
\beta_j \sim \begin{cases}
\mathcal{U}[20,40]/\sqrt{T}, & j\in \mathcal{J}_{\text{id}}\cup \mathcal{J}_{\text{stat}},\\[3pt]
\mathcal{U}[200,400]/T, & j\in \mathcal{J}_{\text{non}},
\end{cases}
\end{equation}
so that the signals of the idiosyncratic and stationary-loaded regressors are $O(T^{-1/2})$, while those of the local-to-unity-loaded regressors are $O(T^{-1})$. This scaling yields a ``local'' detection problem that becomes more demanding with $T$.

We consider the grid
\begin{equation}
K\in\{12,24,48,144,432\},
\qquad
T\in\{100,400,800\},
\qquad
r_0=r_1=3,
\end{equation}
across both settings of the cross-sectional correlation of $\bm\xi_t$ and across all combinations of the three regressor types (subject to at least one type being present). This results in $5\times 3\times 2\times 7 = 210$ designs. All values of $K$ are divisible by 6, so the equal splits described above are exact. For each design, the random elements (loadings, autoregressive parameters, and innovation realizations) are drawn independently conditional on a fixed seed, and all results are reported conditional on the realized parameter draws.

\subsection{Evaluation metrics}
\label{sec:metrics}

To evaluate the simulation results, we focus on two aspects: predictive performance and parameter recovery.
For {\it predictive performance}, each trained model $m$ is used to generate predictions $\hat{\mathbf{y}}_m$ on a test dataset of length $n=100$. We compute the root mean squared error (RMSE) between the true and the predicted values,
\begin{align}
    \mathrm{RMSE}_y(m) := \frac{1}{\sqrt{n}}\left\lVert \mathbf{y} - \hat{\mathbf{y}}_m \right\rVert_2 
    = \sqrt{\frac{1}{n}\sum_{i=1}^{n}\left(y_i - \hat{y}_{m,i}\right)^2}.
\end{align}
To facilitate comparison across models and settings, we report the normalized RMSE, i.e., the RMSE divided by that of the best-performing model $m^*$ in the same simulated dataset, so that $\mathrm{nRMSE}_y(m^*) = 1$:
\begin{align}
    \mathrm{nRMSE}_y(m) := \frac{\mathrm{RMSE}_y(m)}{\min_{m'} \mathrm{RMSE}_y(m')}.
\end{align}
Values above one thus indicate a larger prediction error than that of the best model in the respective dataset.

While predictive performance is arguably a key concern in financial applications, many practitioners also value interpretability, i.e., understanding which variables, if any, drive predictability. We therefore also assess how well the models recover the true parameters. To this end, we compute the analogous RMSE between the true and the estimated coefficient vectors,
\begin{equation}
    \mathrm{RMSE}_\beta(m) := \frac{1}{\sqrt{K}}\left\lVert \boldsymbol{\beta} - \hat{\boldsymbol{\beta}}_m \right\rVert_2,
\end{equation}
where $K$ denotes the number of coefficients. As before, we report the normalized ratio relative to the best-performing model within each simulated dataset,
\begin{equation}
    \mathrm{nRMSE}_\beta(m) := \frac{\mathrm{RMSE}_\beta(m)}{\min_{m'} \mathrm{RMSE}_\beta(m')}.
\end{equation}
Since the Random Forest does not yield coefficient estimates, it is not considered in the assessment of parameter recovery.
Unnormalized results are provided in Appendix \ref{ap:sim_results}.



\subsection{Results: Predictive Performance}\label{subsec:pred}

\begin{figure}
    \centering
    \includegraphics[width=\linewidth]{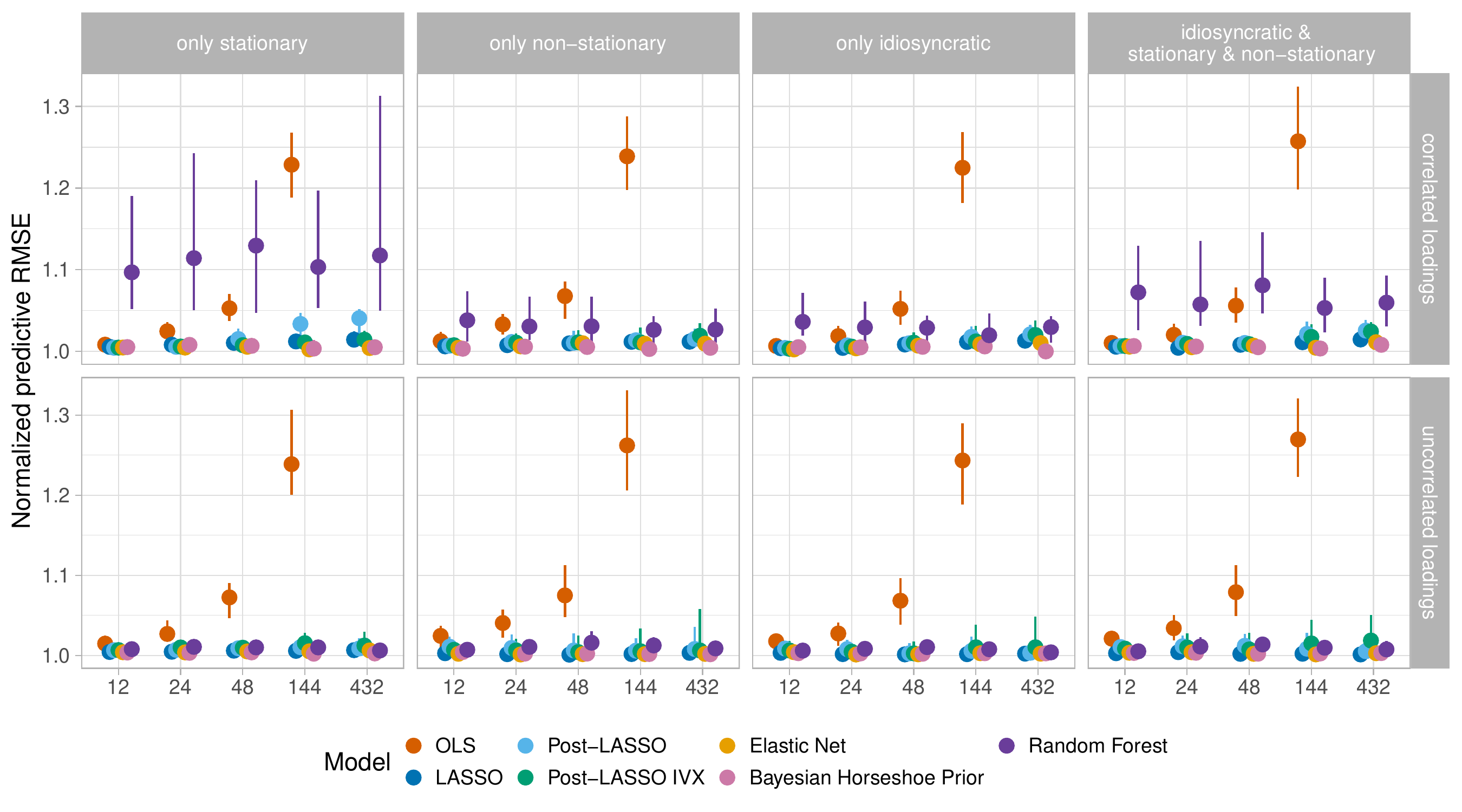}
    \includegraphics[width=\linewidth]{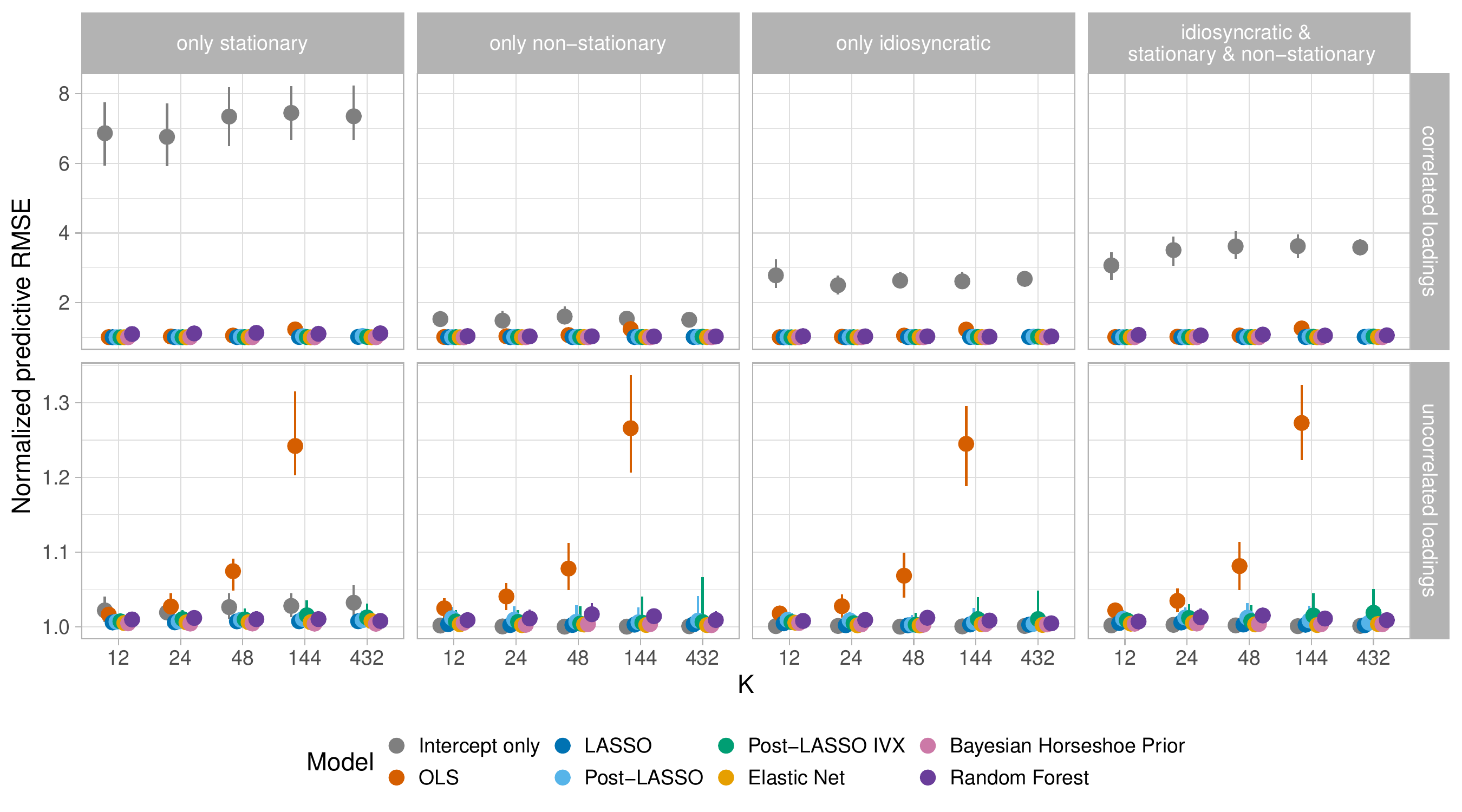}
    \caption{Normalized predictive RMSE (nRMSE) across simulation settings with $T = 400$, excluding (top) and including (bottom) the intercept-only model. Each panel shows the normalized predictive RMSE as a function of the number of regressors $K$ for a given combination of loading structure (correlated vs. uncorrelated) and data-generating process. The ratio is normalized such that the best-performing model within each simulated dataset takes the value 1. Points denote the median ratio across 100 simulation replications, and error bars extend to the upper and lower quartile. OLS cannot be computed for $K = 432$, as the number of regressors exceeds the number of observations ($T = 400$).}
    \label{fig:rmse_predict}
\end{figure}

We first examine the predictive performance of the models across the simulation settings. The top panel of Figure~\ref{fig:rmse_predict} shows the normalized RMSE (nRMSE) of each model, i.e., its RMSE relative to that of the best-performing model in the respective dataset. Overall, the differences in the nRMSE between the models grow with the number of regressors $K$. With correlated loadings, the Random Forest performs worst, with the exception of OLS when $K$ approaches $T$, where this unregularized estimator overfits (for $K>T$, OLS cannot be computed at all). With uncorrelated loadings, the Random Forest is somewhat closer to the remaining models, whereas OLS already performs poorly for smaller $K$. 

This suggests that a plain LASSO is capable of outperforming widely used competitors, notwithstanding the theoretical reasons to expect poor performance in our setup, which stem from persistence and the ensuing spurious correlation in high dimensions. 

This being said, the Bayesian model with the regularized horseshoe prior is consistently among the best-performing models and is largely insensitive to $K$. The Elastic Net also performs well, but deteriorates somewhat with increasing $K$ in some settings, such as uncorrelated loadings with only stationary regressors or correlated loadings with only idiosyncratic regressors. Post-LASSO and Post-LASSO IVX perform relatively poorly in all settings: together with the Random Forest, they yield the highest nRMSE and are sensitive to increasing $K$. 

We interpret this finding as suggesting that, in the present scenario of high persistence and high dimensionality, which gives rise to spurious correlation, regularization beyond the standard $L_1$-penalty is beneficial, as both the regularized horseshoe prior and the Elastic Net are known to deal with correlation among predictors more effectively than the plain LASSO.

The bottom part of Figure \ref{fig:rmse_predict} presents the same plot with the addition of an intercept-only model (shown in grey), which includes no regressors. In the settings with correlated loadings, all other models substantially outperform the intercept-only baseline in terms of predictive RMSE. The intercept-only model performs worst in the purely stationary setting, both with correlated and uncorrelated loadings. However, for the three regressor configurations only non-stationary, only idiosyncratic, and all three types combined with uncorrelated loadings the intercept-only model performs comparably to or even better than the more complex models. This suggests that our DGP mirrors typical return predictability applications in which true coefficients, if non-zero at all, are arguably small, making it challenging to extract predictive information from the regressors.

Overall, the results indicate that high-dimensional return predictability models require regularization approaches capable of handling predictor correlation and of imposing sufficiently strong shrinkage to reduce to even benchmark null models without relevant predictability.

\subsection{Results: Parameter Recovery}
\label{subsec:recov}

\begin{figure}[ht]
    \centering
    \includegraphics[width=\linewidth]{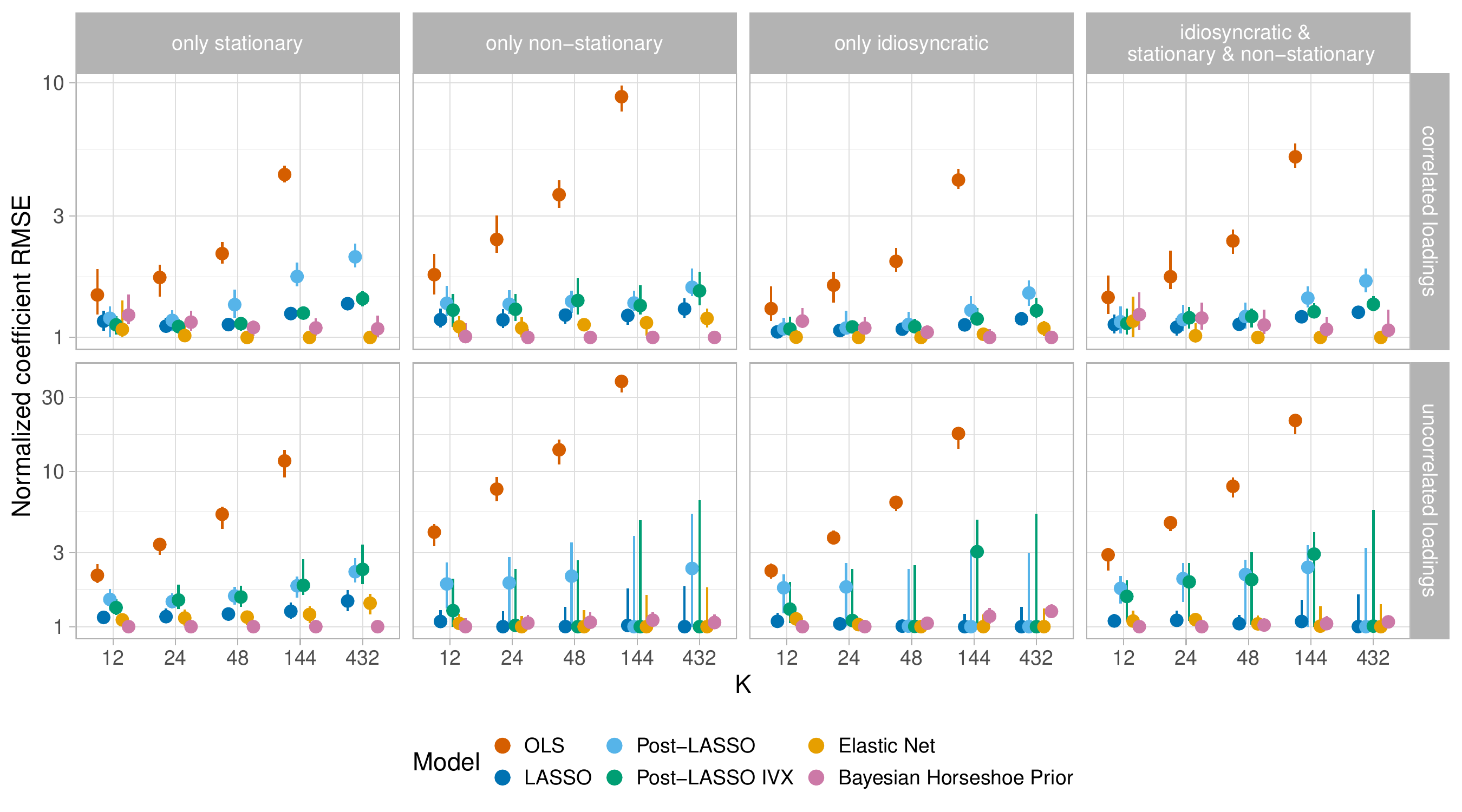}
    \caption{Normalized coefficient RMSE (nRMSE) across simulation settings with $T = 400$. Each panel shows the normalized coefficient RMSE as a function of the number of regressors $K$ for a given combination of loading structure (correlated vs.\ uncorrelated) and data-generating process. The ratio is normalized within each simulated dataset such that the best-performing model takes the value 1. Points denote the median ratio across 100 simulation replications, and error bars extend to the lower and upper quartile. The y-axis is on a logarithmic (base 10) scale. OLS cannot be computed for $K = 432$, as the number of regressors exceeds the number of observations ($T = 400$).
    }
    \label{fig:rmse_coef}
\end{figure}

Figure \ref{fig:rmse_coef} shows the normalized coefficient RMSE ($\mathrm{nRMSE}_\beta$) for the six competing models. The Random Forest is excluded, because it does not estimate the regression coefficients. The pattern largely mirrors the predictive performance results. Again, OLS struggles to recover the true parameters in particular when $K$ approaches $T$. The $L_1$-based approaches again perform substantially better than this benchmark.

Across most settings, the Elastic Net and the Bayesian model with the regularized horseshoe prior again perform best under this metric, achieving the best parameter recovery. In settings with correlated loadings, the LASSO and Post-LASSO IVX models perform similarly, whereas Post-Lasso performs worst in the majority of settings, and its disadvantage relative to the other models grows with $K$.

For uncorrelated loadings with only stationary regressors, the Bayesian horseshoe model performs best, followed by the Elastic Net and standard LASSO, while Post-Lasso and Post-Lasso IVX perform comparably poorly. The same ordering is observed when all three regressor types are present. In the purely non-stationary setting, all models except Post-Lasso and OLS achieve similar parameter recovery.

Overall, these results are in line with the findings from the previous subsection. In particular, they again indicate that plain $L_1$-based approaches are useful relative to unregularized benchmarks such as OLS. They are, however, outperformed by techniques that are better capable of handling the spurious correlation arising in the present setup of high-dimensional and persistent, and therefore spuriously correlated predictors for martingale-difference type dependent variables such as stock returns.

\section{Revisiting U.S.\ excess return predictability}
\label{sec:casestudy}

In addition to the simulation study, we apply and compare the methods on a real-world dataset. We use the equity-premium dataset of \citet{goyal/etal2024comprehensive}, which extends the original dataset and study of \citet{GoyalWelch2008}. We restrict attention to the monthly variables, which comprise a candidate set of 28 predictors, ranging from valuation ratios to macroeconomic, risk, sentiment and stock-market measures. Since the variables become available at different points in time, we only retain those available from 1927 onward, which leaves 19 predictors. A complete overview of these variables is given in Table~\ref{tab:casestudy_variables} in Appendix~\ref{ap:casestudy}. The pairwise correlations among the selected predictors reach up to $0.81$, and about $15\%$ of the pairs have an absolute correlation above $0.5$. In addition to the specification with the 19 selected predictors, we consider a second specification that includes all 171 pairwise interactions, which results in 190 predictors. The target is the excess return of the following month, i.e.\ the return minus the risk-free rate.

Instead of a single train--test split, we evaluate all models with an expanding-window (walk-forward) scheme. Before each test year from 2007 to 2025, every model is refit on all data available up to the end of the previous year, so that the training window grows by one year at a time. The initial training window therefore comprises 960 months (1927--2006) and grows to 1{,}176 months for the last test year. Within each window, the predictors and the target are standardized using the training data only, and the predictions are transformed back to the original scale. The historical mean, i.e., the intercept-only model, serves as the benchmark.

\begin{figure}
    \centering
    \includegraphics[width=\linewidth]{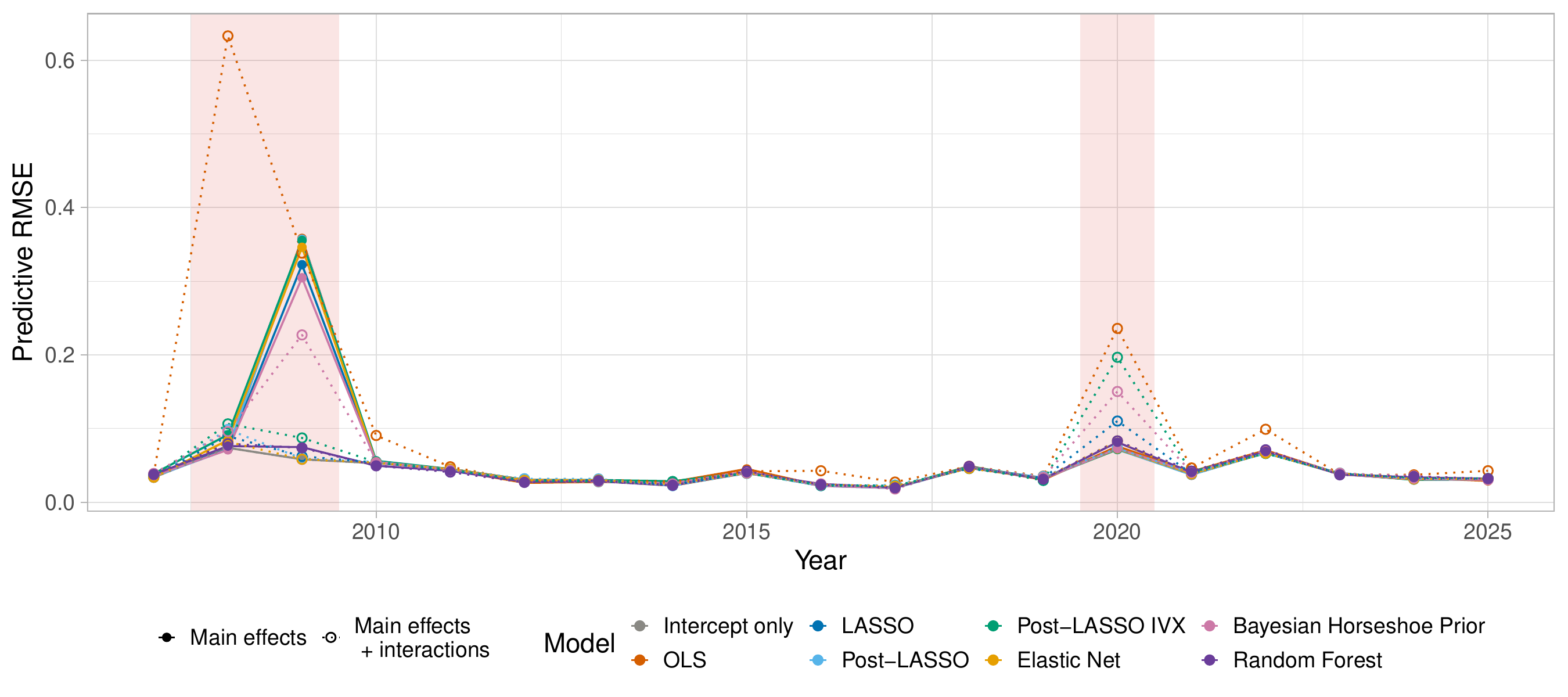}
    \caption{Predictive RMSE by test year for the forecasts of the monthly excess return, 2007--2025. Each line shows the 
    RMSE of one model over the 12 monthly forecasts of a test year. Solid lines denote the models with main effects only ($K=19$), dotted lines 
    the models with all pairwise interactions added ($K=190$). The intercept-only model (historical mean) serves as a benchmark. Shaded areas 
    mark the crisis years 2008, 2009 and 2020.}
    \label{fig:casestudy_rmse_predict}
\end{figure}

Figure~\ref{fig:casestudy_rmse_predict} shows the predictive performance, measured by the RMSE, of all models for the test years 2007--2025. Each model is fitted twice: once using only the main effects (solid lines), and once with all pairwise interactions in addition (dotted lines). In most years, all models perform comparably to the intercept-only benchmark; the exception is OLS with interactions, which has a slightly higher RMSE than the other models in several non-crisis years as well. The models differ noticeably only in the years 2008, 2009, and 2020, in which the RMSE of several models increases sharply. These years coincide with the financial crisis of 2008/2009 and the outbreak of the COVID-19 pandemic in 2020, events that are by their nature difficult to forecast. In 2008, OLS with interactions, which estimates all 190 coefficients without regularization, is affected most strongly, with an RMSE of about $0.6$. In 2009, all linear models with main effects only (OLS, the LASSO-type models, the Elastic Net, and the Bayesian horseshoe model) reach an RMSE of about $0.3$ to $0.35$, several times that of the benchmark, whereas the Random Forest and the intercept-only model are hardly affected. With interactions, in contrast, the LASSO-type models and the Elastic Net remain close to the benchmark in 2009, while the Bayesian horseshoe model reaches about $0.23$. In 2020, OLS (about $0.24$), the Post-LASSO IVX (about $0.20$), and the Bayesian horseshoe model (about $0.15$) with interactions perform worst. The models thus cope with these events to very different degrees, which may be related to which predictors they select and how much weight they assign to them.

\begin{figure}
    \centering
    \includegraphics[width=\linewidth]{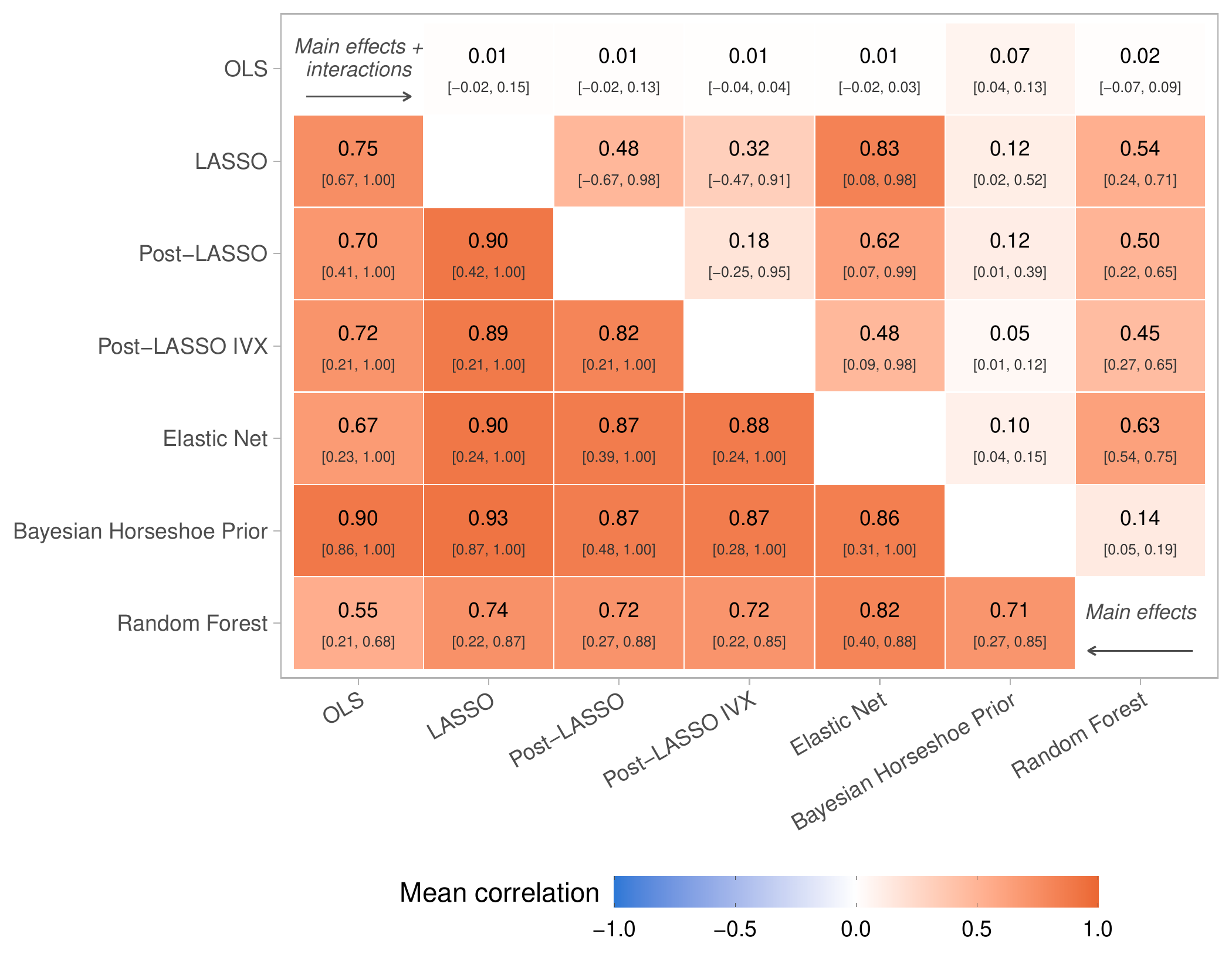}
    \caption{Pairwise correlation between the absolute coefficient estimates of the models in the case study, for the specification with main effects only (below the diagonal, $K = 19$) and the specification with all pairwise interactions (above the diagonal, $K = 190$). Coefficients are on the standardized scale, and for the Random Forest the variable importance is used. The correlation is computed separately for the fit of each test year. The color and the large number in each cell show the mean over the test years, and the interval below it shows the minimum and maximum.}
    \label{fig:casestudy_coef_corr}
\end{figure}

To examine which predictors the models consider important, we compare the magnitudes of their coefficient estimates. Figure~\ref{fig:casestudy_coef_corr} shows the pairwise correlations between the absolute coefficients of the models, computed separately for each test year and then summarized by their mean, minimum, and maximum. For the Random Forest, which provides no coefficient estimates, we use the variable importance instead. Each correlation is computed over the variables that at least one of the two models sets to a non-zero value; variables that both models set to zero are excluded. 
With main effects only, the correlations between the models are mostly high. The LASSO-type models (LASSO, Post-LASSO, and Post-LASSO IVX), the Elastic Net and the Bayesian Horseshoe Prior reach mean correlations of $0.82$ to $0.93$ with each other, which means that they assign large coefficients to the same variables. The correlations of OLS with these models are somewhat lower ($0.67$ to $0.90$), and the Random Forest, whose importance measure is of a different nature, has the weakest correlations ($0.55$ to $0.82$), with the highest for the Elastic Net. The minimum values show that the agreement varies over the test years: for several pairs, the correlation is as low as $0.2$ in some years, while the maximum is close to one.
With interactions, the agreement is much lower: OLS has mean correlations of only $0.01$ to $0.07$ with the other models, the Bayesian horseshoe model $0.05$ to $0.14$ with the other models, and only the LASSO and the Elastic Net remain closely aligned ($0.83$).

As a complementary measure that ignores the size of the coefficients, Figure~\ref{fig:casestudy_jaccard} in Appendix~\ref{ap:casestudy} shows the Jaccard similarity of the selected variables, i.e. the share of variables selected by both models among all variables selected by at least one of them. With main effects only, the LASSO-type models and the Elastic Net reach a mean similarity from $0.55$ to $0.64$. The Bayesian Horseshoe Prior is less similar to the other models ($0.31$ to $0.46$). With interactions, the similarity decreases for pairs involving the Post-LASSO (to $0.37$ to $0.44$ compared to $0.55$ to $0.59$), while it stays at a similar level for the remaining pairs (about $0.59$ to $0.65$). For the Bayesian horseshoe model with interactions, the 95\% credible interval excludes zero for only two to five interaction terms per year, and these hardly overlap with the variables selected by the other models (the similarity is at most $0.04$ in any year), so that its mean similarity to all other models is essentially zero.

The performance differences between the models do not seem to reflect a general ranking of the methods but rather how each model reacts to extreme predictor values, as the year 2009 illustrates. With main effects only, all linear models (OLS, the LASSO-type models, the Elastic Net, and the Bayesian horseshoe model) forecast strongly negative returns between January and June 2009 (between $-0.43$ and $-0.52$ in March, compared with an actual return of $0.09$) and reach an RMSE of five to six times that of the benchmark, whereas the Random Forest and the intercept-only model are hardly affected. In the window ending in 2008, the cross-validated penalty of the LASSO-type models and the Elastic Net is so small that they retain all 19 predictors and thus behave much like OLS. Their forecasts are dominated by the three valuation ratios \texttt{d/y}, \texttt{e/p}, and \texttt{d/e}, which carry large coefficients of opposite signs and took extreme values in early 2009. The linear models thus extrapolate, which the Random Forest cannot do.

Including interactions changes the picture. In 2009, the LASSO-type models and the Elastic Net set nearly all coefficients to zero (at most 19 of 190 are non-zero), and their forecasts remain close to the historical mean. OLS with interactions, in contrast, produces erratic forecasts and an RMSE of $0.34$. The Bayesian horseshoe model with interactions selects two or three interaction terms with large coefficients, mainly \texttt{d\_e\_rdsp} and \texttt{dfy\_rdsp}, which are already estimated at about the same size before the crisis. Their products with the extreme predictor values of early 2009 lead to forecasts between $-0.14$ and $-0.32$ in the first half of the year and an RMSE of $0.23$, which is still smaller than in the main-effects specification ($0.31$). The failure in 2009 is thus an extrapolation problem: coefficients estimated on pre-crisis data are applied to extreme predictor values. In 2020, the Post-LASSO IVX ($0.20$) and the Bayesian horseshoe model ($0.15$) with interactions perform worst apart from OLS ($0.24$), the former possibly because the IVX filter works less well for interacted predictors, whose persistence properties are less clear.

Outside the crisis years, the pooled RMSE of all methods with main effects is only $0.3\%$ to $3.3\%$ larger than that of the historical mean, and the same holds with interactions ($0.4\%$ to $2.5\%$), except for OLS ($29\%$ larger). No method improves on the intercept-only benchmark.

These findings are in line with the well-known difficulty of predicting the equity premium out of sample \citep{GoyalWelch2008}, and they suggest that the monthly predictors considered here contain little information beyond the historical mean. This mirrors the simulation results, in which the intercept-only model performs comparably to or better than the more complex models in several settings. The case study thus illustrates the conservative behavior of the LASSO-type models and the Elastic Net, which often reduce to the benchmark when the signal is weak. Put differently, these models can shrink to what may be the efficient forecast in an informationally efficient market and thereby avoid overfitting.

\section{Conclusion}\label{sec:discuss}
This paper addresses true parameter recovery and forecasting performance in so-called ``predictive regressions'' for stock returns. Such regressions, despite their conceptual simplicity, face several econometric challenges. These include a large number of potential predictors, many of which may be highly persistent and yet used to model martingale-difference type of dependent variables. These predictors may be genuinely, but also, via their persistence, spuriously correlated. 

Regularization techniques such as the LASSO and its many offsprings are popular tools in such and many other high dimensional predictive problems. Yet, predictor correlation may give rise to the concern that the performance of LASSO-type approaches might deteriorate substantially relative to more stylized sparse and i.i.d.~setups in which these techniques have often been analyzed.

This paper documents, both via extensive simulations as well as empirical applications, the result that LASSO approaches appear to be, relative to some other classical and modern approaches for the predictive regression problem, somewhat robust in terms of both parameter recovery and predictive performance, even in the presence of high predictor persistence and predictor correlation. However, we document that additional relevant gains are possible: approaches such as horseshoe-prior based Bayesian techniques or the Elastic Net that are less reliant on sparsity and low predictor correlation than pure $L_1$-penalization-based approaches such as the plain LASSO outperform the latter in terms of both predictive performance as well as parameter recovery. 

In future work, it may be of interest to investigate other, e.g., denser designs as well as the performance of further members of the large variety of extant machine learning approaches such as boosting in the present context. Similarly, quantile regression approaches may be relevant for value-at-risk-type rather than mean-based analysis and yet be affected by similar considerations of potential spurious regressions in persistent environments, making a similar analysis worthwhile. 

\section*{Acknowledgments}

This research was supported by the German Research Foundation (DFG) via Collaborative Research Cluster 391 "Spatio-Temporal Statistics for the Transition of Energy and Transport" – 52038852.

\setlength{\bibsep}{2pt}
\singlespace
\bibliographystyle{chicago}
\bibliography{references}

\clearpage

\appendix

\section{Additional simulation results \label{ap:sim_results}}

\begin{figure}[h!]
    \centering
    \includegraphics[width=\linewidth]{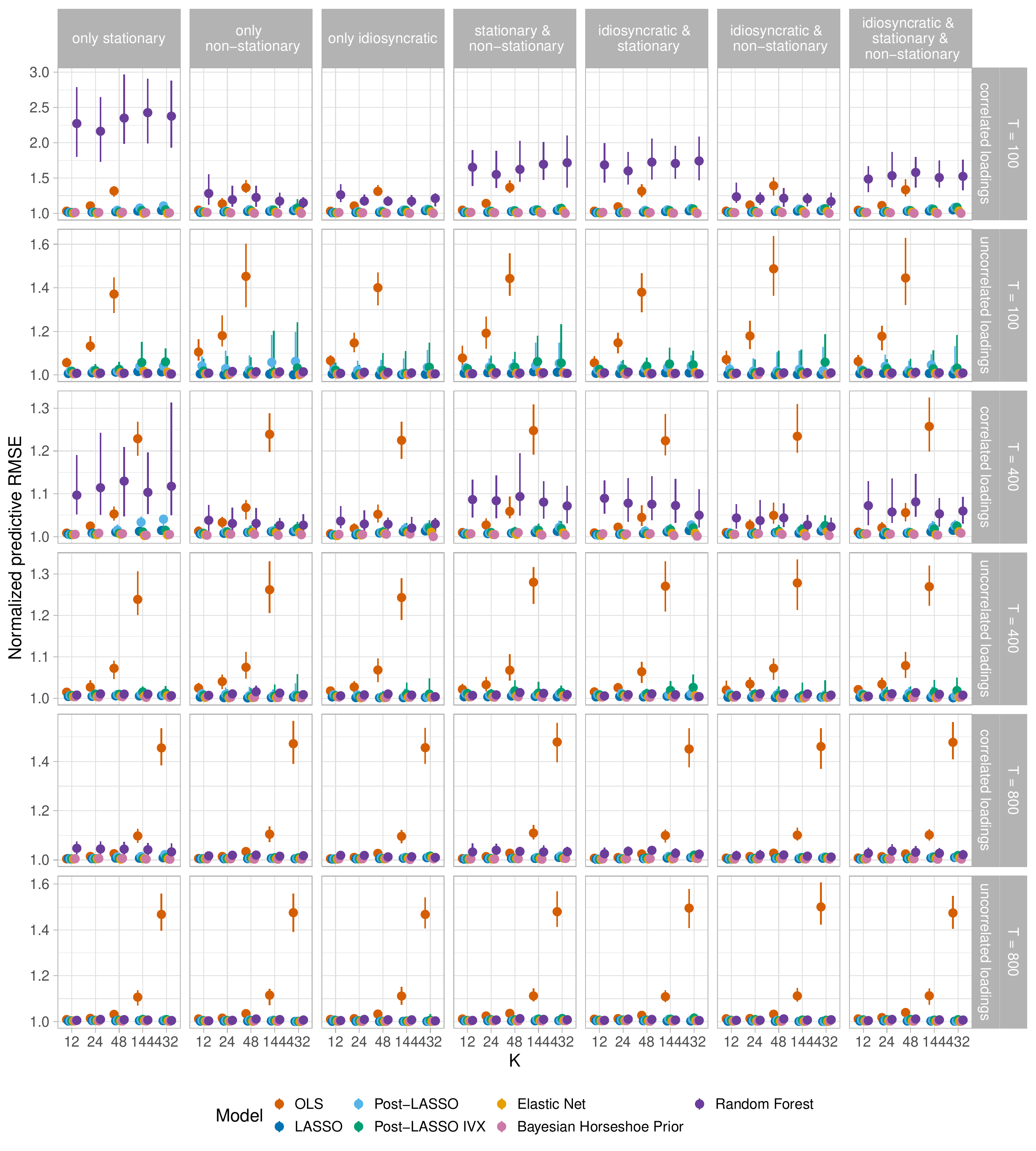}
    \caption{Normalized predictive RMSE across simulation settings. Each panel shows the normalized predictive RMSE as a function of the number of regressors $K$ for a given combination of loading structure (correlated vs. uncorrelated) and data-generating process. The ratio is normalized such that the best-performing model within each simulated dataset takes the value 1. Points denote the median ratio across 100 simulation replications, and error bars extend to the upper and lower quartile. OLS cannot be computed for $K > T$.}
    \label{fig:rmse_ratio_predict_all}
\end{figure}

\begin{figure}[h!]
    \centering
    \includegraphics[width=\linewidth]{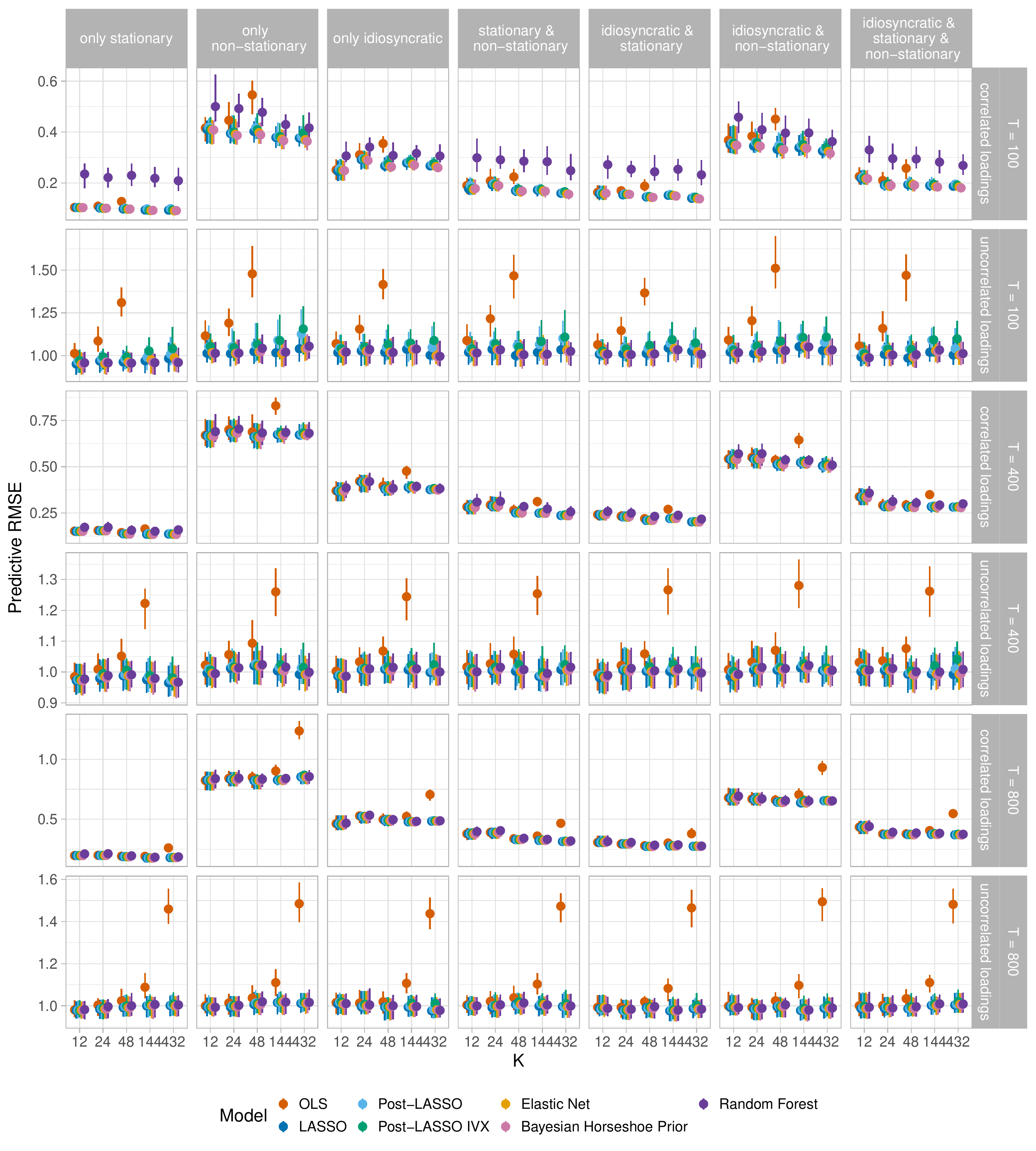}
    \caption{Predictive RMSE across simulation settings. Each panel shows the predictive RMSE as a function of the number of regressors $K$ for a given combination of loading structure (correlated vs. uncorrelated) and data-generating process. Points denote the median across 100 simulation replications, and error bars extend to the upper and lower quartile. OLS cannot be computed for $K > T$.}
    \label{fig:rmse_predict_all}
\end{figure}

\begin{figure}[h!]
    \centering
    \includegraphics[width=\linewidth]{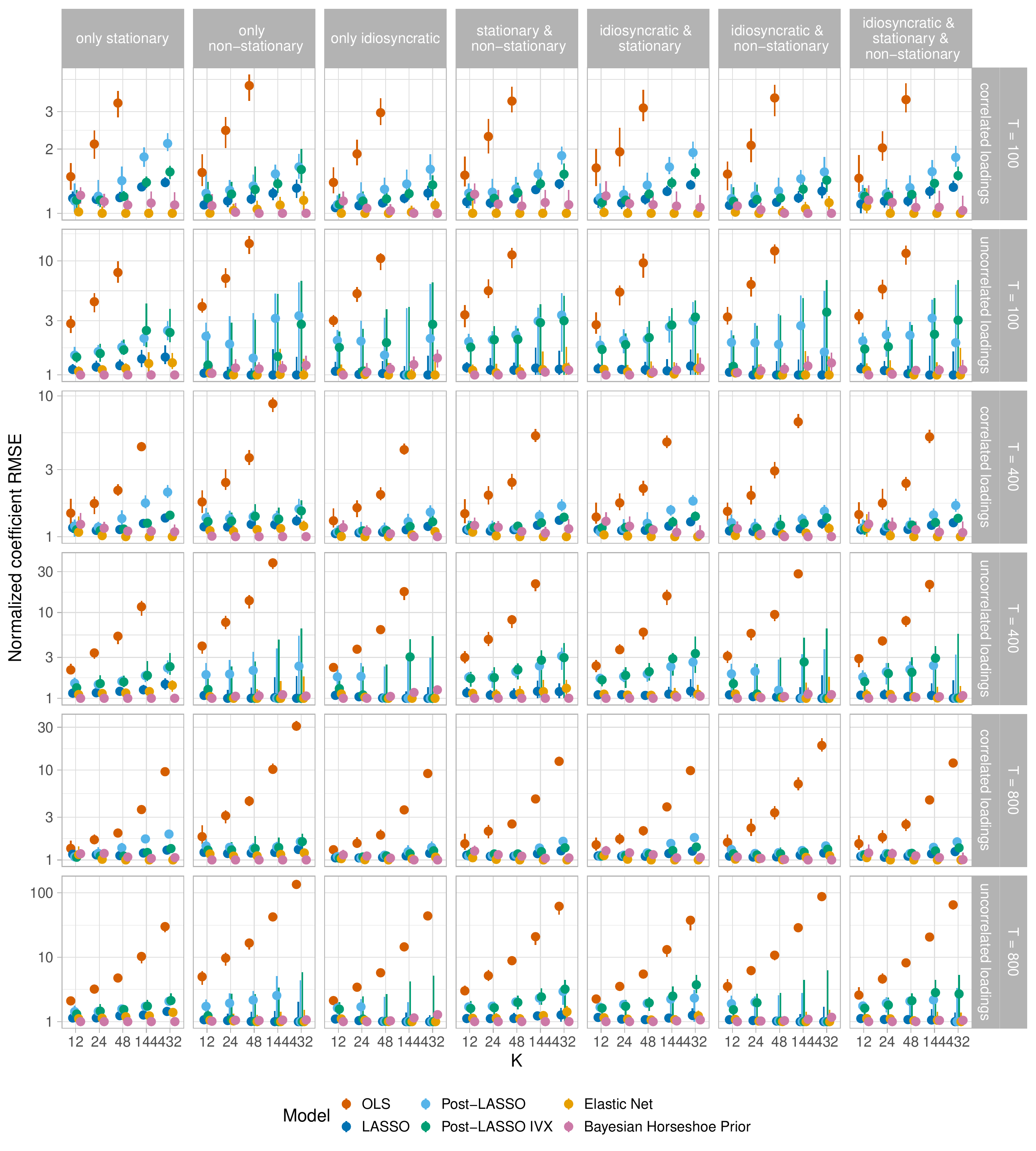}
    \caption{Normalized coefficient RMSE across simulation settings. 
    Each panel shows the normalized coefficient RMSE as a function of the number of regressors $K$ for a given combination of loading structure (correlated vs. uncorrelated) and data-generating process. The ratio is normalized such that the best-performing model within each simulated dataset takes the value 1. Points denote the median ratio across 100 simulation replications, and error bars extend to the upper and lower quartile. The y-axis is on a logarithmic (base 10) scale. OLS cannot be computed for $K > T$.}
    \label{fig:rmse_ratio_coef_all}
\end{figure}

\begin{figure}[h!]
    \centering
    \includegraphics[width=\linewidth]{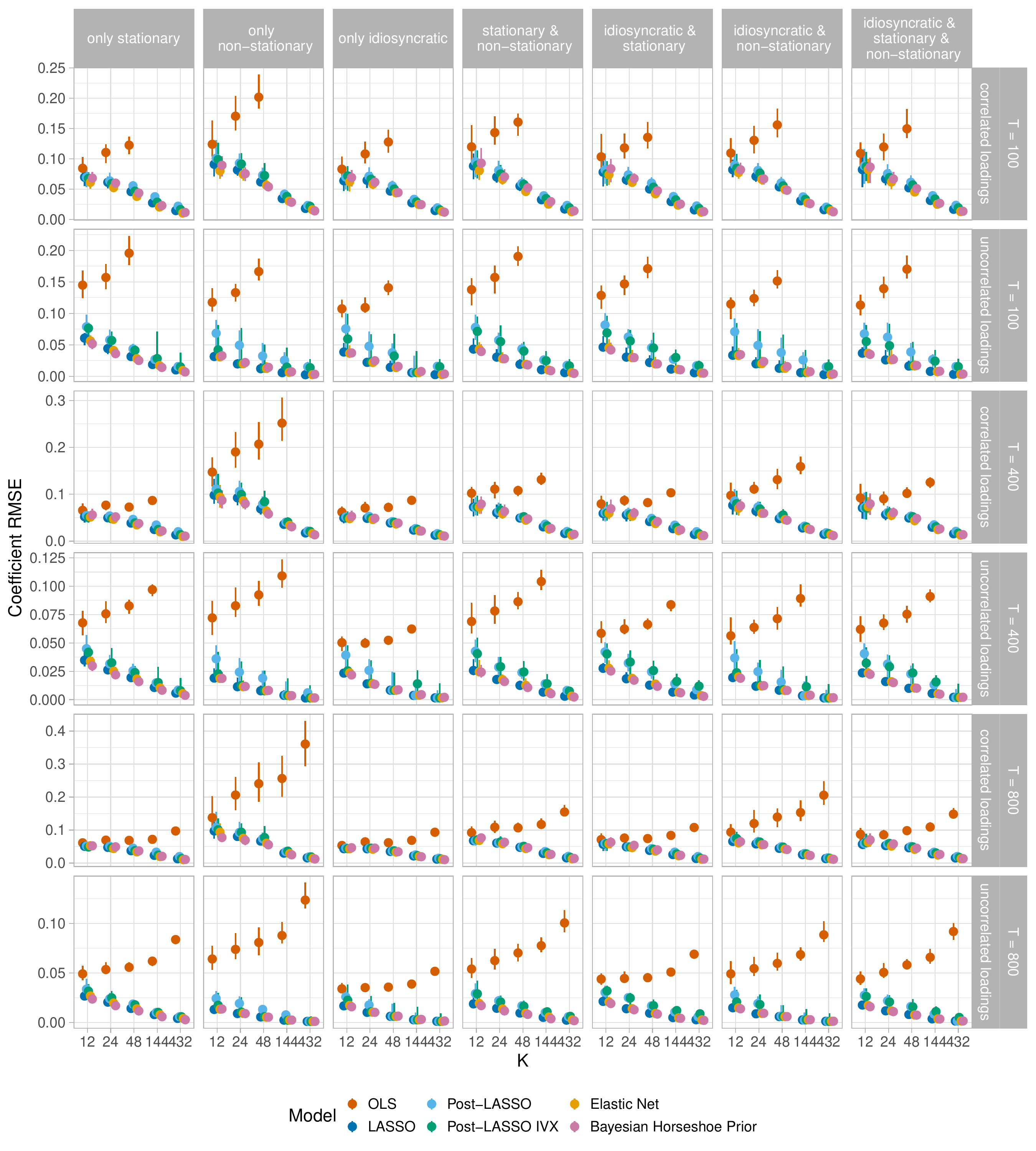}
    \caption{Parameter recovery RMSE across simulation settings. 
    Each panel shows the parameter recovery RMSE as a function of the number of regressors $K$ for a given combination of loading structure (correlated vs. uncorrelated) and data-generating process. Points denote the median across 100 simulation replications, and error bars extend to the upper and lower quartile. OLS cannot be computed for $K > T$.}
    \label{fig:rmse_coef_all}
\end{figure}

\clearpage
\section{Additional results: Predictability of U.S.\ excess returns \label{ap:casestudy}}

\begin{table}[h!]
\centering
\small
\caption{\label{tab:casestudy_variables}Selected monthly predictors of the case study \citep{goyal/etal2024comprehensive}.}
\begin{tabular}{llp{9.5cm}}
\toprule
Variable & Name & Description\\
\midrule
\texttt{d/y} & dividend yield & Dividends (twelve-month moving sum) relative to the lagged price level\\
\texttt{e/p} & earnings-price ratio & Earnings (twelve-month moving sum) relative to the price level\\
\texttt{d/e} & dividend payout ratio & Dividends relative to earnings\\
\texttt{b/m} & book-to-market ratio & Book value relative to market value of the Dow Jones Industrial Average\\
\texttt{tms} & term spread & Long-term government bond yield minus the T-bill rate\\
\texttt{dfy} & default yield spread & Yield of BAA-rated minus AAA-rated corporate bonds\\
\texttt{dfr} & default return spread & Return on long-term corporate bonds minus return on long-term government bonds\\
\texttt{infl} & inflation & Change in the Consumer Price Index (all urban consumers), lagged by one month\\
\texttt{ntis} & net equity expansion & Twelve-month moving sum of net equity issues by NYSE-listed stocks relative to their total market capitalization\\
\texttt{svar} & stock variance & Stock market variance, computed from squared daily returns\\
\texttt{lzrt} & illiquidity & Log of the number of zero returns, an illiquidity measure adjusted for tick-size reductions\\
\texttt{wtexas} & oil price changes & Price changes of West-Texas Intermediate crude oil \\
\texttt{skvw} & average stock skewness & Cross-sectional average of the monthly skewness of individual stocks \\
\texttt{tail} & cross-sectional tail risk & Time-varying tail risk estimated from the cross-section of stock returns \\
\texttt{fbm} & book-to-market factor & Single factor extracted from the cross-section of book-to-market ratios by partial least squares \\

\texttt{dtoy} & distance to Dow 52-week high & Scaled difference between the current Dow Jones index level and its 52-week high \\
\texttt{dtoat} & distance to Dow all-time high & Difference between the current Dow Jones index level and its all-time high \\
\texttt{rdsp} & return dispersion & Cross-sectional standard deviation of returns of 100 size and book-to-market portfolios\\
\texttt{avgcor} & average correlation & Average correlation among the 500 largest stocks, weighted by market capitalization\\
\bottomrule
\end{tabular}
\end{table}

\begin{figure}
    \centering
    \includegraphics[width=\linewidth]{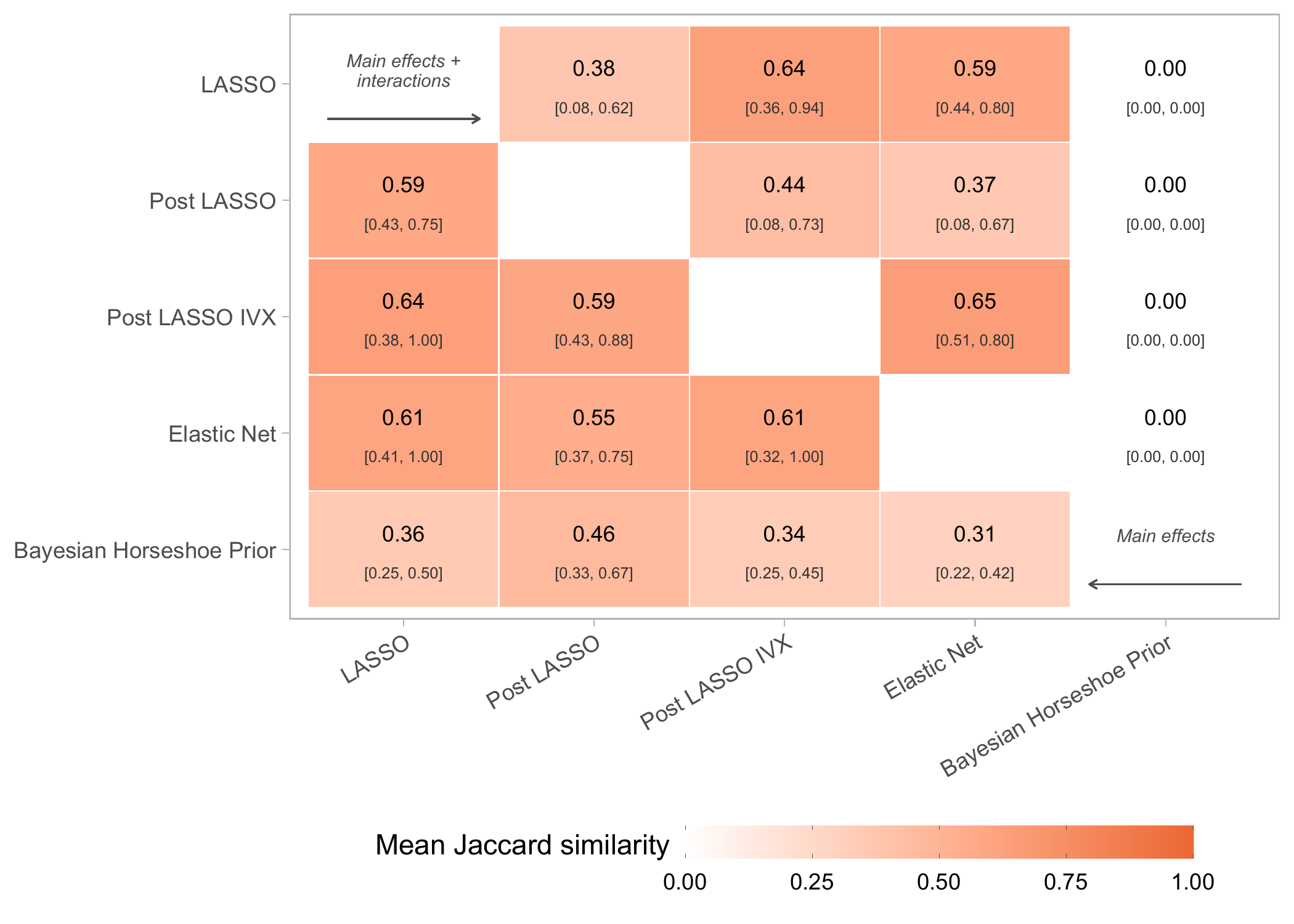}
    \caption{Pairwise Jaccard similarity of the selected variables for the specification with main effects only (below the diagonal, $K=19$) and with all pairwise interactions (above the diagonal, $K=190$). The Jaccard similarity is the number of variables selected by both models divided by the number of variables selected by at least one of them, so that it equals one for identical selections and zero for disjoint selections. A variable is selected if its coefficient is non-zero (LASSO-type models and Elastic Net) or if its 95\% credible interval excludes zero (Bayesian Horseshoe Prior). The similarity is computed separately for the fit of each test year. The color and large number in each cell show the mean over the test years, and the interval below shows the first and third quartile. Years in which neither model selects a variable are excluded. OLS and Random Forests do not select variables, so they are not presented.}
    \label{fig:casestudy_jaccard}
\end{figure}

\end{document}